\documentclass[twocolumn,twoside,5p,preprint]{elsarticle}
\biboptions{sort&compress}

\usepackage[T1]{fontenc}
\usepackage[utf8]{inputenc}
\usepackage[english]{babel}
\usepackage{amssymb,amsthm,amsmath,amstext,amsbsy,amsopn}
\usepackage{bbm}
\usepackage{graphicx}
\usepackage{isotope}
\usepackage{float}
\usepackage[dvipsnames]{xcolor}
\usepackage{orcidlink}
\usepackage{hyperref}
\hypersetup{
    colorlinks = true,
    citecolor  = blue,
    linkcolor  = blue,
    urlcolor  = blue
}

\newcommand{\la}{\langle}
\newcommand{\ra}{\rangle}

\newcommand{\ket}[1]{\vert #1 \rangle}
\newcommand{\bra}[1]{\langle #1 \vert}

\newcommand{\elma}[3]{\langle #1 \vert #2 \vert #3 \rangle}

\newcommand{\elem}[2]{{$^{#2}$}\text{#1}}

\newcommand{\ai}{\textit{ab initio}}
\newcommand{\ie}{i.e.}
\newcommand{\eg}{e.g.}
\newcommand{\keft}{$\chi$EFT}

\newcommand{\MeV}{\text{MeV}}

\newcommand{\deltago}{$\Delta$NNLO$_\text{GO}$}
\newcommand{\magicint}{1.8/2.0~(EM)}
\newcommand{\emarthuis}{1.8/2.0~(EM7.5)}
\newcommand{\emarthuisshort}{EM7.5}
\newcommand{\texas}{N$^3$LO$_\text{Texas}$}

\begin{document}

\allowdisplaybreaks

\title{Probing chiral interactions in deformed nuclei with coupled-cluster theory}

\address[tud]{Technische Universit\"at Darmstadt, Department of Physics, 64289 Darmstadt, Germany}
\address[emmi]{ExtreMe Matter Institute EMMI, GSI Helmholtzzentrum f\"ur Schwerionenforschung GmbH, 64291 Darmstadt, Germany}
\address[mpik]{Max-Planck-Institut f\"ur Kernphysik, Saupfercheckweg 1, 69117 Heidelberg, Germany}

\author[tud]{M.~Aytekin \orcidlink{0009-0006-0429-3973}}
\ead{mualla.aytekin@tu-darmstadt.de}

\author[tud]{B.~Bally \orcidlink{0000-0002-1802-6802}}
\ead{benjamin.bally@tu-darmstadt.de}

\author[tud,emmi,mpik]{A.~Tichai \orcidlink{0000-0002-0618-0685}}
\ead{alexander.tichai@tu-darmstadt.de}

\begin{abstract}
\textit{Ab initio} calculations of atomic nuclei are continuously expanding towards new and increasingly exotic regions of the nuclear chart. In particular, the quest to describe nuclei approaching the neutron dripline has motivated the development of new families of nuclear interactions derived from chiral effective field theory. In this work, we employ state-of-the-art deformed coupled-cluster calculations to investigate the performance of several chiral interactions along the neon isotopic chain, extending towards the neutron dripline. The pronounced quadrupole collectivity in this region, particularly the transition into the island of inversion, provides a stringent and complementary benchmark for nuclear interactions. Our results highlight the importance of collective many-body correlations in assessing the predictive capabilities of chiral interactions and establish deformed nuclei as a valuable testing ground for \ai{} nuclear theory.
\end{abstract}

\maketitle

\section*{Introduction}
The \ai{} description of atomic nuclei has significantly advanced in recent years due to novel developments in many-body theory~\cite{Herg20review}, new generations of nuclear interactions~\cite{Arthuis2026em75,Hu2026texas}, and the continuous increase in computational power.
By combining systematically improvable many-body techniques
with inter-nucleon forces obtained from chiral effective field theory (\keft)~\cite{Wein90NFch,Epel2020prec,Hamm20RMP,Machleidt2024}, first-principles calculations offer the promise of 
predictive power with control over theoretical uncertainties~\cite{Ekstrom:2022yea}.
Over the last years, this has led to a variety of nuclear structure applications, ranging from nuclear masses~\cite{Herg14MR,soma2014medmass,leistenschneider2018n32,Stroberg2021,Tichai2024bcc} and radii~\cite{Novario2020a,Koszorus2021,Heinz2025,Gustafsson2025,Wolfgruber2025,Mueller2025,Demol2026bcc}, low-lying spectroscopy~\cite{Frosini2021mrII,Frosini2021mrIII,Hagen2022PCC,Tichai:2024dmrg,Sun2025,Zhou2025,Heinz2025}, electromagnetic response and giant resonances~\cite{Mior16dipole,Porro2024response3,Porro2025multipole,bonaiti2026sum,bacca2026giant,Porro:2026ynl}, 
through to new physics searches~\cite{Yao2020,Belley2024uq0nu,Bonaiti2024,Door2025ytterbium}.
The mild computational scaling with the number of particles of expansion-based \ai{} approaches has enabled applications in heavy-mass nuclei~\cite{Morr17Tin,Arthuis2020a,Miyagi2021,Hebeler:2022aui,Vernik2026a}, including calculations of doubly-magic lead isotopes \elem{Pb}{208}~\cite{Hu2021lead} and \elem{Pb}{266}~\cite{Bonaiti2025heavy}, and even more recently, deformed nuclei in the actinide region~\cite{Scalesi2026u8}.

In the past, the application of \ai{} methods beyond very light systems was mainly limited to closed-shell nuclei.
In that case, traditional frameworks that build an expansion on top of a spherical Slater determinant are available; most notably, many-body perturbation theory (MBPT)~\cite{Tichai2020review}, Green's function (GF) techniques~\cite{Cipo13Ox}, the in-medium similarity renormalization group (IMSRG) approach~\cite{Herg13IMSRG}, or coupled-cluster (CC) theory~\cite{hagen2014a}.
In open-shell nuclei, however, strong collective correlations such as pairing or multipole deformations play an important role. For such systems, symmetry-conserving product states are either unsuitable, since the expansion can become ill-defined, or inefficient, requiring prohibitively high expansion orders to capture these correlations.
In recent years, symmetry-breaking and -restoration techniques have emerged as powerful tools to generalize many-body expansion methods and overcome these limitations. 
In this direction, deformed~\cite{Novario2020a,Yuan2022dimsrg,Hu2024deform,Scalesi2026dscgf} and superfluid~\cite{Soma13GGF2N,soma2014medmass,Sign14BogCC,Tichai18BMBPT,Tichai2024bcc} reference states have been used with great success to target a variety of open-shell systems. The most sophisticated methods further include the restoration of broken symmetries necessary in finite quantum systems~\cite{Herg14MR,Duguet2014su2,Duguet2015u1,Yao2020,Frosini2021mrI,Frosini2021mrII,Frosini2021mrIII,Hagen2022PCC,Hagen2026octupole,hagen2026projeom}. Alternatively, valence-space techniques offer a complementary route to open-shell nuclei~\cite{Stro17ENO,Stroberg2019,He2024factor}.

In parallel to the development of novel many-body methods, new generations of chiral interactions are continuously being developed to improve saturation properties~\cite{Ekst17deltasat}, nuclear radii in medium-mass systems~\cite{Arthuis2026em75}, or dripline physics in neutron-rich environments~\cite {Hu2026texas}. Most commonly, low-energy constants (LECs) of chiral interactions are fixed in few-body systems, possibly including properties of heavier nuclei such as the charge radius of \elem{O}{16}~\cite{Ekst15sat} or the binding energy of \elem{Ca}{40}~\cite{Elhatisari2024matching}. In most cases, the performance of newly proposed interactions is primarily tested in closed-shell or near-spherical nuclei~\cite{Ekst15sat,Jian20N2LOGO,Hu2026texas,Arthuis2026em75},
leaving properties of deformed nuclei often unexplored. 

In this Letter, we employ axially deformed CC theory in strongly deformed neon ($Z=10$) isotopes to probe the interaction sensitivity of the nuclear shell structure and the emergence of the neutron dripline, considering a variety of widely used chiral two- and three-nucleon forces.
We discuss in detail the various many-body correlations that drive the ground-state energies and the associated theoretical uncertainty.
We observe qualitative differences between interaction sets that can be attributed to different intrinsic states---in particular when approaching and crossing into the $N=20$ island of inversion at \elem{Ne}{30}.
This work promotes deformed nuclei as a fertile test ground for benchmarking the predictive power of new interactions in the presence of strong quadrupole correlations.

\section*{Theoretical framework}

In this work, we aim for the solution of the many-body Schr\"odinger equation
\begin{equation}
 \label{eq:schro}
    H \ket{\Psi} = E \ket{\Psi}\, ,
\end{equation}
considering nuclear Hamiltonians constructed from \keft\, which take the general form
\begin{equation}
    H = T_\text{int.} + V_\text{2N} + V_\text{3N} \, ,
\end{equation}
where $T_\text{int.}$ denotes the (intrinsic) kinetic energy, and $V_\text{2N}$ and $V_\text{3N}$ the nuclear two- and three-nucleon interaction, respectively.

The starting point of our many-body calculations is the generation of reference states through the self-consistent solution of the Hartree-Fock (HF) equations~\cite{RingSchuck}, exploring the manifold of axially deformed Slater determinants with good parity. The Slater determinant of lowest energy is denoted by 
\begin{equation}
    \ket{\Phi} = \prod_{i=1}^A c^\dagger_i \ket{0} \, ,
\end{equation}
where $\ket{0}$ is the bare vacuum and $\{c_i^\dagger, c_i\}$ is a set of creation/annihilation operators. The HF energy is given by the expectation value $E_\text{HF} = \elma{\Phi}{H}{\Phi}$.
In doubly open-shell nuclei, the variational HF minimum usually corresponds to a deformed solution with a non-vanishing (intrinsic) quadrupole moment
\begin{equation}
    \langle Q_{20} \rangle \equiv \elma{\Phi}{Q_{20}}{\Phi} = \elma{\Phi}{r^2 Y_{20}}{\Phi} \, .
\end{equation}
Here, $r$ is the nucleon position and $Y_{20}$ is a spherical harmonic.
To quantify the deformation of the many-body states, we introduce two quadrupole deformation parameters
\begin{equation}
    \beta_\text{e} \equiv \frac{4\pi \langle Q_{20} \rangle}{3 R_0^2 A} \, , \qquad
    \beta_\text{m} \equiv \frac{4\pi \langle Q_{20} \rangle}{5 R_m^2 A} \, ,
\end{equation}
where the first \emph{empirical} parameter employs the phenomenological estimate for the nuclear radius, ${R_0 = 1.2 \, A^{1/3}}$~fm~\cite{RingSchuck}, whereas the second parameter uses the calculated root-mean-square matter radius, ${R_m = \sqrt{\elma{\Phi}{r^2}{\Phi}/A}}$.
We further explore the energy surface as a function of the quadrupole deformation ${E_\text{HF} (\beta) = \elma{\Phi(\beta)}{H}{\Phi(\beta)}}$, by constraining the mean-field solution self-consistently to have the desired deformation $\beta$ on average.

Starting from the HF minimum, the fully correlated wave function is then obtained using the coupled-cluster (CC) expansion \cite{Shav09MBmethod,bartlett2007a,hagen2014a}
\begin{equation}
  \label{eq:ccansatz}
    \ket{\Psi} = e^T \ket{\Phi}  \, ,
\end{equation}
where $T = T_1 + T_2  + ... + T_A$ denotes the cluster operator and $T_n$ denotes the component with $n$-particle-$n$-hole excitations, \eg{},
\begin{equation}
    T_2 = \frac{1}{4} \sum_{abij}
    t^{a b}_{ij} \, c^\dagger_{a} c^\dagger_{b} c_{j} c_{i} \, ,
\end{equation}
where indices $a, b, c, ...$ label the particle states (unoccupied in the reference state) whereas the indices $i, j, k, ...$ label the hole states (occupied). 
Introducing the similarity-transformed Hamiltonian $\tilde H \equiv e^{-T} H_N e^{T}$ for the normal-ordered Hamiltonian $H_N = H - E_\text{HF}$, the correlation energy associated with the CC wave function is given by 
\begin{equation}
    \Delta E_\text{CC} = \elma{\Phi}{\tilde H}{\Phi} \, .
\end{equation}
While the expansion of Eq.~\eqref{eq:ccansatz} is exact, the cluster operator must be truncated in practice to be numerically tractable.
In this work, we will consider two different truncations. In the simplest case, we use coupled cluster with singles and doubles (CCSD), \ie{}, we set $T = T_1 + T_2$.
The cluster amplitudes are determined by solving the equations%
\begin{subequations}
    \begin{align}
        \la \Phi^a_i | \tilde H | \Phi \ra &= 0 \, , \\
        \la \Phi^{ab}_{ij} | \tilde H | \Phi \ra &= 0 \, ,
    \end{align}%
\end{subequations}
that left-decouple the similarity-transformed Hamiltonian from particle-hole excitations.

The CCSD approach allows for cheap numerical calculations and empirically accounts for about $90\%$ of the total correlation energy. 
In order to obtain a more accurate description, we further consider the so-called $\Lambda$-CCSD(T) approach that includes an approximate contribution from the triples amplitudes ($T_3$)~\cite{KucharskiNonIterativeT}.
We use linear-response theory to parametrize the left eigenstate as
\begin{equation}
  \label{eq:ccleft}
    \bra{\Psi} = \bra{\Phi}(1+\Lambda)e^{-T}  \, ,
\end{equation}
where $\Lambda = \Lambda_1 + \Lambda_2$ is a de-excitation operator truncated at the two-body level.
From the set of $\Lambda$ amplitudes we evaluate the non-iterative $\Lambda$-CCSD(T) contribution via
\begin{align}
    \delta E_T = \la \Phi | (1+\Lambda) \tilde H T_3^{[2]} | \Phi \ra \, ,
    \label{eq:Etriples}
\end{align}
where we introduced an approximate triples amplitude 
\begin{align}
    (T_3^{[2]})_{ijk}^{abc} = \frac{\la \Phi^{abc}_{ijk}| \tilde H_\text{CCSD}|\Phi\ra}{\epsilon^{abc}_{ijk}} \, .
\end{align}
The energy denominator $\epsilon^{abc}_{ijk} \equiv \epsilon_i + \epsilon_j + \epsilon_k - \epsilon_a - \epsilon_b - \epsilon_c$ is computed using HF single-particle energies.
The resulting $\Lambda$-CCSD(T) energy correction incorporates all diagrams up to fourth-order in many-body perturbation theory, and does not require an iterative solution of the $\Lambda_3$ and $T_3$ amplitudes~\cite{Shav09MBmethod}. This offers a good balance between computational cost and accuracy.

As we consider a truncated CC expansion on top of a deformed reference state $\ket{\Phi}$, the CC wave function does not have a good total angular momentum $J$. This requires the restoration of rotational invariance of the CC wave function $\ket{\Psi}$ using projected CC theory; see Refs.~\cite{Duguet2014su2,Qiu2019,Hagen2022PCC,Sun2025,Hagen2026octupole}. Here, we adopt the  simplified approach of Ref.~\cite{Novario2020a} and compute an \emph{ad hoc} energy correction from a projected HF (PHF) calculation based on the underlying HF minimum
\begin{equation}
    E_\text{PHF}^{J} = \frac{\la \Phi | H P^J | \Phi \ra}{\la \Phi | P^J | \Phi \ra} \, ,
\end{equation}
where $P^J$ is the angular-momentum projection operator. For an axially symmetric wave function with a vanishing projection along the $z$-axis, it takes the form~\cite{bally2021proj,sheikh2021symres}
\begin{equation}
    P^J = \frac{2 J +1}{2} \int_0^{\pi} \text{d}\beta \, \sin \beta \, d^J_{00}(\beta) \, e^{-i \beta J_y} \, ,
\end{equation}
with $\beta$ being the Euler angle, $d^J_{00}$ a Wigner $d$-function and $J_y$ the $y$-axis component of the angular-momentum operator. The energy correction is then defined as
\begin{equation}
\delta E_\text{PHF} \equiv E_\text{PHF}^{J=0} - E_\text{HF} \, .
\end{equation}
For nuclei already well deformed at the mean-field level, we expect this correction to serve as an upper bound for the energy gain from symmetry projection of the correlated CC wave function. Also, we remark that
this (usually) attractive contribution is size-intensive \cite{Hagen2022PCC}, \ie{}, its value does not grow with mass number.
Combining all contributions in our theoretical framework, the total binding energy is given by
\begin{equation}
 \label{eq:etot}
 E = E_\text{HF} + \Delta E_\text{CCSD} + \delta E_T + \delta E_\text{PHF} \, ,
\end{equation}
and is expected to accurately capture both dynamic and static correlation effects in deformed nuclei.

\section*{Model space and uncertainty budget}

The many-body operators are expanded in a spherical Harmonic Oscillator (sHO) basis spanned by single-particle states characterized by their radial quantum number $n$, orbital angular momentum $l$, total angular momentum $j$, and its third component $m_j$. The model space is further defined by specifying the frequency ${\hbar \omega = 16}$~MeV and the maximum principal quantum number 
${e_\text{max} = \max(e =2n + l) = 12}$, which corresponds to including 13 major shells.
In addition, three-body matrix elements are truncated by imposing a collective cut on three-body states ${e_1 + e_2 +e_3 \leq E^{(3)}_\text{max} = 24}$, which is sufficient to obtain converged results up to heavy-mass nuclei~\cite{Miyagi2021,Tichai2024bcc}. Furthermore, the three-body part of the interactions is approximated by employing a rank-reduction technique to generate an effective two-body operator~\cite{Roth12NCSMCC3N,Frosini2021}. The HF and CCSD equations, as well as the triples correction, are solved in the full space. The angular-momentum projection is performed in a smaller model space with $e_\text{max} = 10$ with little loss in accuracy~\cite{zurek2026balancing}. 

In this work, the many-body uncertainty budget is estimated accounting for the following sources: 
\begin{itemize}
\item \textbf{Finite basis size:} The truncation of the model space is accounted for by varying the sHO frequency $\hbar \omega$ by units of $\pm2$ MeV and the resulting variations in binding energies are computed.
\item \textbf{CC expansion:} Based on benchmark studies on \elem{O}{16}, the $\Lambda$-CCSD(T) approximation is expected to capture approximately 98\% of the correlation energy; a corresponding 2\% relative error is assigned to account for neglected higher-order excitations~\cite{tichai2026hbci}. 
\item \textbf{Symmetry restoration:} The PHF correction provides only an approximate account of symmetry restoration, overestimating it by 35-50\% relative to the projected CCSD level; see Ref.~\cite{Hagen2022PCC}. Although no explicit uncertainty is assigned here, the results should be interpreted with this limitation in mind.
\item \textbf{Competing minima}: In \elem{Ne}{28,30,32} nuclei, two distinct prolate minima appear at similar energies at the mean-field level. To account for this ambiguity, both configurations are tracked and their energy spread is incorporated into the final analysis. 
\end{itemize}
Interaction uncertainties arising from the truncation of the \keft{}  expansion are not included in the present error budget. Although rigorous frameworks exist for estimating chiral truncation errors via Bayesian methods \cite{melendez2017twoN,wesolowski2021threeN}, their full propagation through the studies of deformed systems is left for future investigations.

\section*{Impact of correlations on ground-state energies}
\begin{figure}[t!]
    \centering
    \includegraphics[width=0.95\columnwidth]{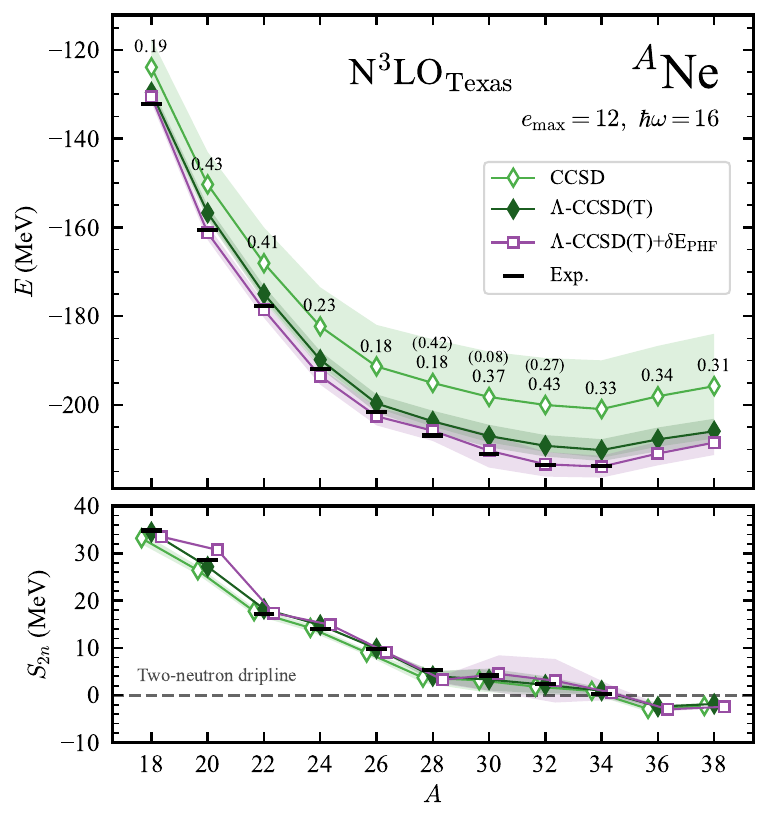}
    \caption{Ground-state energies (top panel) and two-neutron separation energies $S_{2n}$ (bottom panel) for \elem{Ne}{18-38} using the \texas{} interaction. Energies are shown at the CCSD level (light green diamonds), $\Lambda$-CCSD(T) level (dark green triangles) and with the projection correction, $\delta E_{\text{PHF}}$, (purple squares). In the bottom panel the three levels of calculation are offset horizontally for clarity, and the dashed line marks the two-neutron dripline. Experimental values are shown as black lines~\cite{Wang2021AME2020}. The deformation parameter $\beta_\text{m}$ of the reference state is indicated above each point in the top panel,  as well as that of the competing state in parentheses.}
    \label{fig:mbcorrelation}
\end{figure}

As a first application of our framework, we compute the ground-state binding energies for nuclei along the neon isotopic chain for a set of nuclear two- and three-nucleon forces derived from \keft: the \magicint{} interaction from Ref.~\cite{Hebe11fits}, the \deltago{} interaction from Ref.~\cite{Jian20N2LOGO}, the \emarthuis{} interaction from Ref.~\cite{Arthuis2026em75} and the \texas{} interaction from Ref.~\cite{Hu2026texas}. 

We start by discussing the contribution of each term in Eq.~\eqref{eq:etot}, \ie{}, we explicitly disentangle $i)$ CCSD correlation energies, $ii)$ leading triples effects, and $iii)$ static correlations from symmetry projection.
In the top panel of Fig.~\ref{fig:mbcorrelation}, we display an overview of total ground-state energies of even-mass neon ($Z=10$) isotopes, evaluated at different levels of many-body approximation using the \texas{} interaction. Similar results are obtained for the other interactions. We further list for all nuclei the values for the deformation parameter $\beta_m$ of the underlying HF reference state, ranging from $0.1$ to $0.5$.
For the presented case, the deformed mean-field reference state accounts for about 50\% of the total binding energy, while the remaining 50\% is due to correlation effects. The CCSD truncation captures the bulk of the residual correlations in a size-extensive manner such that the value of $\Delta E_\text{CCSD} / A$ is (roughly) constant.
Still, the resulting energies deviate substantially from experiment, and 3p-3h correlations yield a sizeable net attractive contribution. This correction is again size-extensive, growing approximately linearly with mass number.
In the final step, the contribution from angular-momentum projection gives an overall net attractive effect that does not scale with mass number. The precise size of this contribution, which is of the order of 1--5 $\MeV{}$, depends on the nucleus considered.

In a complementary way, in the bottom panel of Fig.~\ref{fig:mbcorrelation}, we consider two-neutron separation energies
\begin{align}
    S_{2n}(N,Z) \equiv E(N-2,Z) - E(N,Z) \, ,
\end{align}
as differential quantities signaling shell closures and the position of the neutron dripline.
The size-extensive contributions due to particle-hole excitations lead to strong correlations among the ground-state energies of neighboring systems, resulting in very little sensitivity of the $S_{2n}$ values. Nucleus-dependent corrections from angular-momentum projection also only marginally impact two-neutron separation energies, except locally for $^{20}$Ne.

\begin{figure}[t!]
    \centering
    \includegraphics[width=0.95\columnwidth]{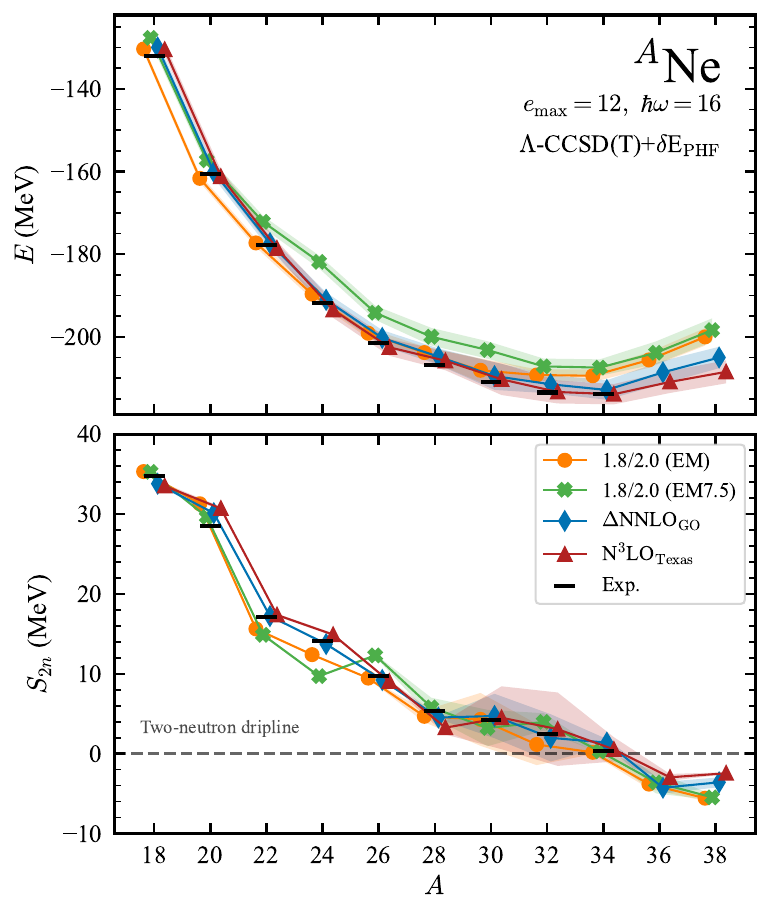}
    \caption{Ground-state energies (top panel) and two-neutron separation energies $S_{2n}$ (bottom panel) for \elem{Ne}{18-38}, for the \magicint{} (orange circles), \emarthuis{} (green crosses), \deltago{} (blue diamonds), and \texas{} (red triangles) interactions.  Experimental values are shown as black lines~\cite{Wang2021AME2020}, and the dashed line in the bottom panel marks the two-neutron dripline.}
    \label{fig:intsens}
\end{figure}

\section*{Neutron dripline and interaction sensitivity}

We next investigate the sensitivity of the total binding energy to the underlying chiral Hamiltonian employed.
Here, all results are obtained from the full-fledged implementation of our framework, \ie{}, binding energies are computed including all terms in Eq.~\eqref{eq:etot}. 

Figure~\ref{fig:intsens} shows the total binding energies (top panel) and two-neutron separation energies (bottom panel) for the different chiral interactions considered in this work.
While the \deltago{} and \texas{} interactions mostly agree with each other and with experimental data up to $^{34}$Ne, with \magicint{} we find that ground-state energies of neon isotopes are well described only up to the mass number $A \approx 30$. Adding more neutrons leads to a deterioration of our results compared to experimental data, and an increasing discrepancy up to the heaviest measured isotope \elem{Ne}{34} \cite{Ahn19_neon}. These findings are consistent with multi-shell VS-IMSRG calculations using the same chiral interaction~\cite{Miyagi2020}. 
On the other hand, the \emarthuis{} interaction clearly stands apart. Indeed, it exhibits a systematic underbinding across the isotopes studied, and the trend for the $S_{2n}$ is qualitatively wrong, especially around $A=24$. As discussed in the following subsection, this can be related to the different mean-field deformation predicted for $^{24}$Ne and to competing minima near the $N=20$ region. 

For $A \leq 26$, the uncertainty on the $S_{2n}$ values is negligible, \ie{}, smaller than the width of the connecting lines. In contrast, the enhanced uncertainty bands around the $N=20$ region reflect the presence of multiple competing prolate configurations. Although these configurations have similar binding energies, the choice of reference state noticeably affects the $S_{2n}$, which are sensitive to small energy differences.
Interestingly, all interactions predict the neutron dripline at \elem{Ne}{34} ($N=24$), consistent with experimental observations. For the case of the \magicint{} interaction $^{34}$Ne is barely bound with $S_{2n} = 0.17(23)$~MeV.
Beyond the dripline, the predictions of different interactions start diverging. However, a quantitative conclusion about the neutron-rich systems requires an explicit treatment of continuum degrees of freedom~\cite{Hu2020gamow} that are not taken into account in the present work.

\section*{Deformation properties of the reference states}

\begin{figure}[tb!]
    \centering
    \includegraphics[width=0.95\columnwidth]{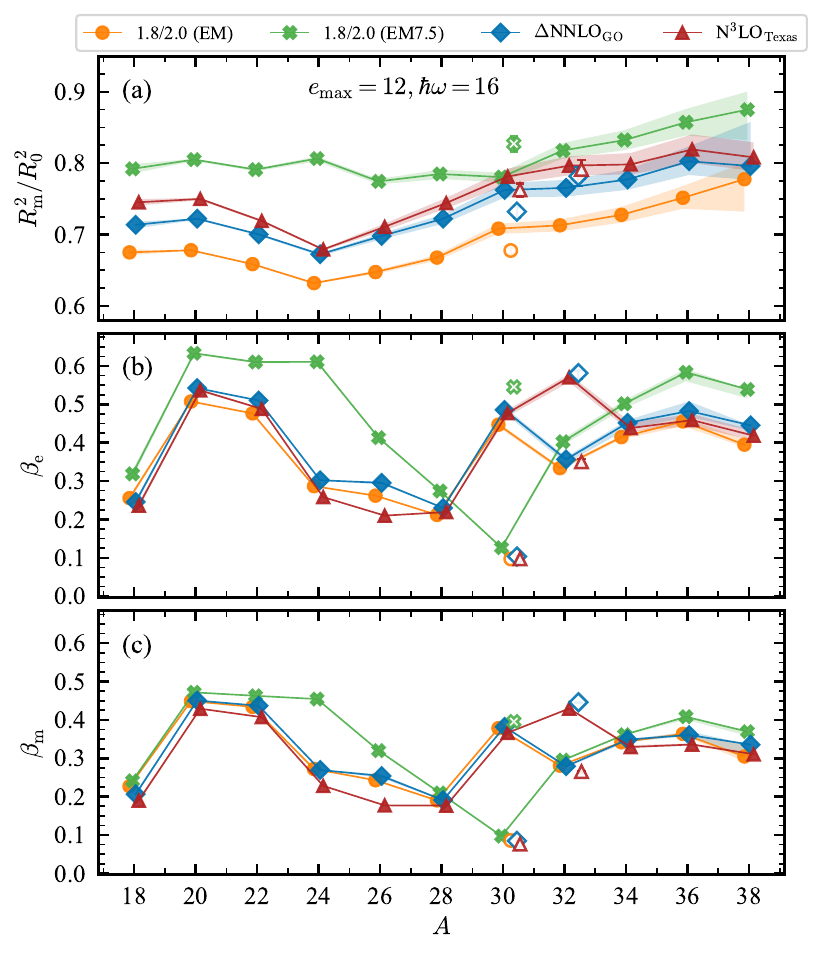}
    \caption{Radii and quadrupole deformations of the axially symmetric HF reference states for \elem{Ne}{18-38}.
    (a) Mean-square matter radius $R^2_\text{m}$ normalized to $R^2_0$. 
    (b) Variation of deformation parameter $\beta_\text{e}$ defined via the empirical radius.
    (c) Variation of deformation parameter $\beta_\text{m}$ defined via the matter radius.
    Lines and filled symbols show the ground state solutions at  $\hbar\omega = 16$~MeV and the shaded bands show the spread for $\hbar\omega = 14-18$~MeV. Open symbols show solutions of competing shapes, with corresponding error bars. Points are slightly offset in $A$ for visibility.}
    \label{fig:intsens2}
\end{figure}

We finally perform a more detailed analysis of the reference state $|\Phi\rangle$ and its sensitivity to the underlying chiral interaction. Figure~\ref{fig:intsens2} shows selected ground-state properties evaluated at the mean-field level.  Looking at the middle panel, the \emarthuis{} interaction exhibits, at first glance, a systematic shift toward larger deformations, as evidenced by higher $\beta_\text{e}$ values across the isotopic chain with the notable exception of \elem{Ne}{30}. However, when inspecting $\beta_\text{m}$ in the lower panel, we find that the deformation parameter decreases globally while the predictions from different interactions agree much more closely except for a few specific cases, which will be discussed individually. This overall change in deformation is closely tied to the radius operator $r^2$, which drives the magnitude of the quadrupole moment as $Q_{20} \sim r^2 Y_{20}$. To isolate the intrinsic shape deformation more consistently, one must account for the self-consistent spatial extent predicted by each Hamiltonian. By normalizing to the mean-field matter radius $R_m$ of each interaction (shown in the upper panel of Fig.~\ref{fig:intsens2}) rather than dividing by a fixed empirical baseline $R_0$, $\beta_m$ provides a more accurate and meaningful point of comparison across different chiral interactions.

A closer inspection of the predicted nuclear radii reveals that the \emarthuis{} interaction yields systematically the largest radii, whereas the \magicint{} yields the smallest. We attribute this to the refitted $c_D/c_E$ values, which increase the charge radius consistently throughout the nuclear chart \cite{Arthuis2026em75}. Recent (spherical) Bogoliubov CC calculations \cite{Tichai2024bcc,Marino2025openshell} in the tin chain demonstrated that the mean-field results employing the \emarthuis{} interaction tend to give larger values of the charge radius than correlated calculations, whereas other interactions exhibit the opposite effect \cite{Demol2026bcc}.

\begin{figure*}[t!]
    \centering    \includegraphics[width=0.8\textwidth]{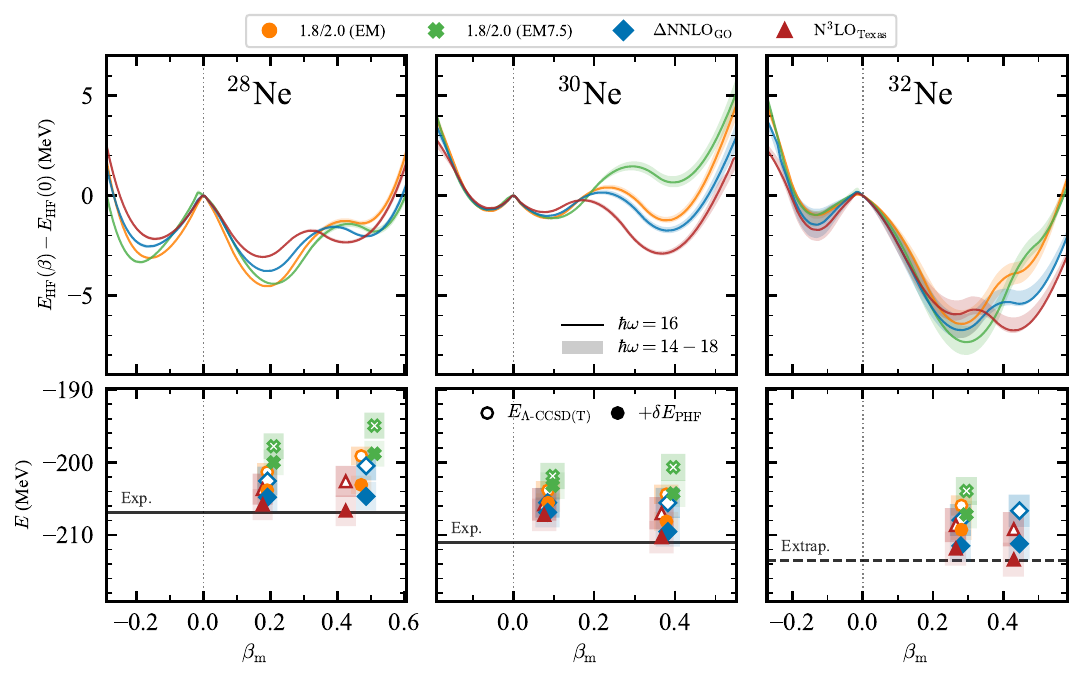}
    \caption{Competing prolate minima in \elem{Ne}{28-32} at different levels of many-body calculations, shown as a function of deformation parameter $\beta_\text{m}$.
    Top panels: Energy surface at the HF level relative to the spherical configuration, $E_\text{HF}(\beta_m) - E_\text{HF}(0)$, for the four interactions. Lines show  $\hbar\omega = 16$~MeV, and the shaded bands show the frequency variation. Bottom panels: total binding energies of competing minima at $\Lambda$-CCSD(T) (open symbols) and with projection correction $\delta E_\text{PHF}$ (closed symbols). The shaded areas show the energy uncertainty (vertical) and the spread of $\beta_\text{m}$ over $\hbar\omega$ (horizontal). Horizontal lines show the AME2020 values \cite{Wang2021AME2020}; the dashed line for \elem{Ne}{32} is an extrapolated value.}
    \label{fig:defen30}
\end{figure*}

One of the cases where both the $S_{2n}$ and $\beta_m$ values differ for the \emarthuis{} relative to the other three chiral forces occurs at \elem{Ne}{24}.
This structural difference can be traced back to a different ordering of the neutron single-particle levels. At $N=14$, the last occupied neutron orbital is the $|m_j|^\pi =  1/2^+$ orbital for \emarthuisshort{}, whereas \magicint{}, \deltago{}, and \texas{} favor the $5/2^+$ orbital. As a result, the $1d_{5/2}$ shell remains only partially filled with \emarthuis{}, driving the larger ground-state deformation of \elem{Ne}{24}. In the Nilsson picture, this corresponds to a crossing between the down-sloping $1/2^+[211]$ level, which originates from the $2s_{1/2}$ shell, and the up-sloping $5/2^+[202]$ level from the $1d_{5/2}$ shell on the prolate side. The microscopic origin of this level ordering, possibly related to the different parametrization of the three-body sector in \emarthuis{}, remains to be investigated. A systematic sensitivity study of the low-energy constants, and a broader survey of deformed nuclei across interactions, are needed to make a more quantitative statement.

Lastly, we investigate in more detail the nuclei near the island of inversion, where the spherical shell closure disappears due to increasing quadrupole deformation. As shown in the top panels of Fig.~\ref{fig:defen30}, two competing prolate minima emerge at the mean-field level for $^{28-32}$Ne, making the choice of reference state ambiguous. For $^{28}$Ne and $^{32}$Ne, the minima are located at moderate deformation ($\beta_m \approx 0.2$–$0.3$) and large deformation ($\beta_m \approx 0.4$–$0.5$), while for $^{30}$Ne a near-spherical minimum at $\beta_m \approx 0.1$ competes with a strongly prolate one at $\beta_m \approx 0.4$. The relative ordering of these minima is highly interaction-dependent. Since projection generally favors more deformed configurations, the energetically lower mean-field minimum does not necessarily remain the ground state upon symmetry restoration. To account for this ambiguity, both configurations are treated separately, and the resulting energies are shown in the lower panels of Fig.~\ref{fig:defen30}. 

Two cases of inversion are found: $i)$ \elem{Ne}{28} with \texas{}, and $ii)$ \elem{Ne}{30} with \emarthuisshort{}. In both cases, the more deformed minimum lies above the less deformed one by 1~MeV at the $\Lambda$-CCSD(T) level. After the projection correction, however, it becomes the ground state, lying lower by $0.7-0.9$~MeV in \elem{Ne}{28} and $0.9-1.2$~MeV in \elem{Ne}{30} across the considered range of $\hbar\omega = 14-18$~MeV. The inversion is driven by the projection energy $\delta E_\text{PHF}$, which is approximately 2~MeV larger for the more deformed state in both nuclei, consistent with the expectation that the rotational energy gain grows with deformation. The resulting energy differences between the two configurations are smaller than the uncertainty on each individual minimum ($\approx 2$~MeV), so the two states should be regarded as nearly degenerate. These results call for further investigation, including a comparison of spectroscopic observables (e.g., $B(E2)$ transition probabilities or charge radii) with experimental data to discriminate between the two configurations.

\section*{Conclusion and outlook}

In this work, we performed large-scale deformed coupled-cluster calculations along the neon isotopic chain employing a variety of modern chiral two- and three-nucleon forces. 
Our framework makes use of axially deformed reference states to capture the strong quadrupole correlations that come into play in these isotopes. 
Particular attention is paid to the estimation of theoretical uncertainties.

We demonstrate that it is necessary to account for both dynamic and static many-body correlations to accurately reproduce experimental binding energies. Being a differential quantity, the two-neutron separation energy is less sensitive to the correlation content of the method. Investigating the sensitivity of these two observables to the underlying chiral interactions, we find that the \emarthuis{} interaction stands apart and is less accurate than the other potentials. In addition, we observe a strong sensitivity of the deformation of the mean-field reference states to the chiral interaction employed. This is particularly true as one approaches the $N=20$ island of inversion, where different minima appear at similar energies. Here, we note that the restoration of rotational invariance has a large effect as it can change the ordering of the minima and thus the correlated results. From a general perspective, this work illustrates the discriminating power of deformed nuclei when evaluating the performance of different chiral forces and calls for more systematic studies of these systems in the future.

Finally, the development and implementation of a full-fledged projected CC framework is required to treat static and dynamic correlations on an equal footing and to target rotational bands in CC theory \cite{Hagen2022PCC,Hagen2026octupole}. Work along these lines is currently ongoing.

\paragraph{Data availability} 
The data presented in this work are openly available on \textsc{Zenodo} \cite{Neon2026Zenodo}.

\paragraph{Use of generative AI} 
The authors used Claude (Anthropic) to improve the wording of the manuscript and to assist with generating plotting scripts. All content was reviewed and edited by the authors, who take full responsibility for the final text and figures.

\section*{Acknowledgements}
We thank T.~Duguet, G.~Hagen, T.~Papenbrock, A.~Schwenk, I.~Svensson, U.~Vernik, and L.~Zurek for useful discussions. We further thank U.~Vernik for providing us with matrix elements for the interactions. The implementation of our CC code is based on the YASTN tensor contraction library~\cite{YASTN}.
This work was supported by the European Research Council (ERC) under the European Union's Horizon Europe research and innovation programme (Grant Agreement No.~101162059).
The authors gratefully acknowledge the computing time provided to them at the NHR Center NHR4CES at TU Darmstadt (project number p0028092). 

\setlength{\bibsep}{0pt}

\bibliographystyle{apsrev4-2}
\bibliography{references_short}

\end{document}